# Pressure-induced superconductivity in $2H$-$TaS_2$ with dilute magnetic Mn intercalation

Xiangzhuo Xing,[1,2,*,†] Na Zuo,[1,2,*] Xiangyu Li,[3,*] Jiajia Feng,[4,*] Guanghao Liang,[1,2] Xiaolei Yi,[5] Yan Meng,[6] Nan Zhou,[3,‡] Xin Chen,[1,2] Xiaofeng Xu,[7] Xuan Luo,[3] Bin Chen,[4,8,9] Yuping Sun,[3,10,11] and Xiaobing Liu[1,2,§]

[1]*Key Laboratory of Quantum Materials under Extreme Conditions in Shandong Province, School of Physics and Physical Engineering, Qufu Normal University, Qufu 273165, China*

[2]*Laboratory of High Pressure Physics and Material Science (HPPMS), Advanced Research Institute of Multidisciplinary Sciences, Qufu Normal University, Qufu 273165, China*

[3]*Key Laboratory of Materials Physics, Institute of Solid State Physics, HFIPS, Chinese Academy of Sciences, Hefei 230031, China*

[4]*Center for High Pressure Science and Technology Advanced Research, Beijing 100193, China*

[5]*College of Physics and Electronic Engineering, Xinyang Normal University, Xinyang 464000, China*

[6]*School of Physics and Electronic Engineering, Jining University, Qufu 273155, China*

[7]*Zhejiang Provincial Key Laboratory of Quantum Precision Measurement, School of Physics and Optical Engineering, Zhejiang University of Technology, Hangzhou 310023, China*

[8]*Shanghai Key Laboratory of Material Frontiers Research in Extreme Environments, Shanghai Advanced Research in Physical Sciences, Shanghai 201203, China*

[9]*School of Science, Harbin Institute of Technology, Shenzhen 518055, China*

[10]*Anhui Province Key Laboratory of Low-Energy Quantum Materials and Devices, High Magnetic Field Laboratory, HFIPS, Chinese Academy of Sciences, Hefei, Anhui 230031, China*

[11]*Collaborative Innovation Center of Advanced Microstructures, Nanjing University, Nanjing 210093, China*

[*]These authors contributed equally to this work.

Corresponding authors: [†]xzxing@qfnu.edu.cn, [‡]zhounan@issp.ac.cn, [§]xiaobing.phy@qfnu.edu.cn

# ABSTRACT

Magnetic intercalation offers a powerful strategy for tuning the physical properties of layered transition-metal dichalcogenides, yet its impact on pressure-induced superconductivity remains largely unexplored. Here, we report pressure-induced superconductivity in nonstoichiometric, dilute Mn-intercalated $2H$-$TaS_2$, namely $2H$-$Mn_{0.089}TaS_2$, whose ambient-pressure ground state is a cluster spin glass. $2H$-$Mn_{0.089}TaS_2$ predominantly retains the parent $2H$ framework without forming the ordered Mn superlattices typical of 1/3 or 1/4 intercalation. In contrast to pristine $2H$-$TaS_2$, no superconducting transition is detected in the low- and intermediate-pressure regime in $2H$-$Mn_{0.089}TaS_2$, consistent with pair breaking by Mn-derived local moments, with additional contributions potentially arising from intercalation-induced disorder scattering. Upon further compression, superconducting signatures emerge near 100 GPa and are progressively enhanced with increasing pressure, with $T_c$ reaching 3.25 K at 147.2 GPa. High-pressure x-ray diffraction measurements reveal no resolvable structural transition up to 132.7 GPa. This differs from the structural modification reported alongside the high-pressure superconducting state of pristine $2H$-$TaS_2$. These results demonstrate that dilute magnetic Mn intercalation substantially reshapes the pressure-dependent superconducting behavior of $2H$-$TaS_2$, establishing nonstoichiometric magnetic intercalation as a promising route for exploring superconductivity in layered materials under extreme compression.

# I. INTRODUCTION

Layered transition-metal dichalcogenides (TMDs) provide an important platform for exploring intertwined charge-density waves (CDWs), superconductivity, strong spin-orbit coupling, and dimensionality-controlled electronic states [1-4]. Among them, $TaS_2$ compounds are particularly attractive because their diverse structural polytypes host markedly different correlated ground states [5-7]. In $2H$-$TaS_2$, superconductivity coexists and competes with CDW order, and pressure strongly modifies this balance by tuning interlayer coupling, carrier density, Fermi-surface topology, and electron-phonon interactions [8-11]. In the high-pressure regime, $2H$-$TaS_2$ exhibits a second superconducting state near 86 GPa, which has been associated with structural transition and carrier redistribution [9]. Other $TaS_2$ polytypes, including $1T$-$TaS_2$ [5, 12, 13] , $4Hb$-$TaS_2$ [14], and $6R$-$TaS_2$ [15], also show pressure-tunable superconductivity accompanied with structural evolution, layer-selective CDW order, interlayer hybridization, and spin-orbit-coupled electronic states. These studies establish $TaS_2$ as a highly pressure-sensitive quantum material family.

Magnetic transition-metal (TM) intercalation introduces an additional chemical degree of freedom into layered dichalcogenides [16]. When magnetic $3d$ TM ions are inserted into the van der Waals gaps of TMDs, they introduce not only charge doping and lattice modulation, but also localized magnetic moments, Ruderman-Kittel-Kasuya-Yosida (RKKY)-type exchange interactions, magnetic anisotropy, and possible magnetic frustration or disorder [16-20]. Magnetically intercalated TMDs have therefore attracted growing attention as tunable van der Waals magnets and as candidate platforms for spintronic functionality [21, 22], momentum-dependent spin splitting and altermagnetism [23-26], and correlated magnetotransport phenomena [27, 28]. However, most previous studies have focused on special intercalation ratios such as 1/3 and 1/4 [16], where the intercalated TM ions commonly form ordered superlattice structures. Recent high-pressure studies have revealed rich magnetic, electronic, and structural evolutions in commensurately intercalated TMDs with fixed stoichiometries [29-33]. By contrast, the pressure response of TMDs with dilute, nonstoichiometric magnetic-TM intercalation remains largely unexplored.

The interplay between magnetism and superconductivity is a central theme in condensed matter physics. In conventional superconductors, magnetic moments and spin-flip scattering generally suppress superconductivity through pair-breaking effects, whereas in many unconventional superconductors, magnetic fluctuations may participate in the pairing interaction [34-36]. Magnetically intercalated $TaS_2$ therefore provides a valuable platform for examining how local moments, magnetic disorder, and superconductivity evolve within a chemically tunable van der Waals system. Our recent work on Mn-intercalated $2H$-$TaS_2$ established such a platform by synthesizing a series of $2H$-$Mn_xTaS_2$ single crystals with $0.089 \leq x \leq 0.472$ [37]. This broad compositional range enables continuous tuning of the magnetic ground state, from a cluster spin glass state at low Mn concentration to an in-plane soft ferromagnetic state at intermediate Mn content and an antiferromagnetic state at higher Mn doping. These results demonstrate that Mn intercalation in $TaS_2$ is not limited to conventional 1/3 or 1/4 commensurate superlattice compounds, but can generate a rich dilute and nonstoichiometric magnetic-intercalation regime, providing a new chemical platform for exploring pressure-induced electronic and superconducting states in magnetic TMDs.

In this work, we focus on 2*H*-$Mn_{0.089}TaS_2$, which has the lowest Mn concentration in our $Mn_xTaS_2$ series [37]. This composition predominantly retains the parent 2*H*-$TaS_2$ crystal structure and avoids the long-range ordered Mn superlattice structures commonly formed at 1/3 or 1/4 intercalation, while still introducing Mn-derived local moments and an ambient-pressure cluster spin glass ground state. As the dilute-Mn counterpart of pristine 2*H*-$TaS_2$, 2*H*-$Mn_{0.089}TaS_2$ offers a particularly direct comparison for identifying how dilute magnetic intercalation modifies the native superconductivity and pressure response of the parent lattice. Our high-pressure measurements reveal no detectable superconducting transition in the low- and intermediate-pressure regime of 2*H*-$Mn_{0.089}TaS_2$, in marked contrast to pristine 2*H*-$TaS_2$. This behavior is consistent with pair-breaking effects associated with Mn local moments, magnetic disorder, and intercalation-induced scattering. Upon further compression, superconducting signatures emerge near 100 GPa and become progressively enhanced at higher pressures. High-pressure x-ray diffraction (XRD) measurements reveal no resolvable structural phase transition up to 132.7 GPa. These findings demonstrate that dilute magnetic intercalation substantially reshapes the pressure-dependent superconducting behavior of 2*H*-$TaS_2$, providing a new avenue for exploring pressure-induced superconductivity in magnetic van der Waals materials.

## II. EXPERIMENTAL DETAILS

2*H*-$Mn_{0.089}TaS_2$ single crystals were synthesized by the chemical vapor transport (CVT) method, as described previously [37]. The ambient-pressure crystal structure was characterized by XRD using a Rigaku SmartLab SE diffractometer and Cu-$K_\alpha$ radiation ($\lambda$ = 1.5418 Å). Electrical transport measurements at ambient pressure were carried out in a Quantum Design Physical Property Measurement System (PPMS-9T). Magnetization measurements were performed using a Quantum Design Magnetic Property Measurement System (MPMS-XL5).

High-pressure electrical transport measurements were conducted using a screw-pressure-type diamond anvil cell (DAC) made of non-magnetic Be-Cu alloy and equipped with 100 μm anvil culets. A hole was drilled in the Re gasket and filled with *c*-BN, which served as both the electrical insulating material and the solid pressure-transmitting medium. Because BN is a solid pressure medium, however, nonhydrostatic stress and pressure gradients cannot be completely avoided, particularly in the megabar regime. Four Pt electrodes were attached to the sample in a four-probe van der Pauw configuration. High-pressure electrical transport measurements were also performed in the Quantum Design PPMS above 1.8 K and, at lower temperatures, in a commercial cryostat equipped with a superconducting magnet and $^{3}He$ insert (TKMS, Cryomagnetics). To eliminate the longitudinal-resistance contribution caused by contact misalignment, the Hall resistance was antisymmetrized using $R_{yx}(H)=[R_{\text{meas}}(+H)-R_{\text{meas}}(-H)]/2$.

For the high-pressure XRD measurements, powdered $2H\text{-}Mn_{0.089}TaS_2$ crystals were loaded into a symmetric DAC equipped with 150 μm culet anvils. The gasket was similarly filled with *c*-BN, after which a sample chamber was drilled and the powdered sample was loaded into the chamber. *c*-BN therefore also served as the solid pressure-transmitting medium. The measurements were carried out using a transmission wide-angle diffractometer (Rigaku, NANOPIX-WE) with Mo $K_{\alpha}$ radiation ($\lambda$ = 0.7093 Å) at room temperature. The two-dimensional diffraction patterns were integrated into one-dimensional profiles using the DIOPTAS program [38]. The lattice parameters were determined by Rietveld refinements using the GSAS-II software package [39]. In all high-pressure experiments, pressure was calibrated using the Raman signal of the diamond anvil [40].

## III. RESULTS AND DISCUSSION

We first conducted the ambient-pressure characterization of $2H\text{-}Mn_{0.089}TaS_2$ single crystals. The single-crystal XRD pattern exhibits only sharp $(00l)$ reflections [Fig. 1(a)], indicating that the plate-like crystals are strongly oriented along the *c* axis. Compared with pristine $2H\text{-}TaS_2$, these reflections shift systematically toward lower angles, consistent with an expansion of the *c*-axis lattice parameter. Specifically, the *c*-axis lattice parameter increases from approximately 12.06 Å in pristine $2H\text{-}TaS_2$ to 12.32 Å in $Mn_{0.089}TaS_2$, corresponding to an expansion of approximately 2.1%. This lattice expansion is consistent with the accommodation of dilute Mn ions within the van der Waals gaps and agrees with the systematic composition-dependent lattice expansion observed in our previous study [37]. Note that, weak shoulders are also visible on the high-angle side of some higher-order $(00l)$ reflections, particularly the (006) and (008) peaks. These features suggest a small distribution of the local *c*-axis lattice parameter, which may arise from local variations in Mn occupancy, stacking configuration, or residual strain associated with the spatially disordered dilute Mn intercalation. Because the $(00l)$ reflections alone do not uniquely determine the stacking sequence, we additionally performed powder XRD measurements and Rietveld refinements on ground $Mn_{0.089}TaS_2$ single crystals. As shown in Fig. S1 [41], all diffraction peaks can be well indexed and refined using the $2H$-$TaS_2$ structural model with space group $P6_3/mmc$, supporting the assignment of the predominant crystallographic phase to the $2H$ structure. This assignment is also consistent with our systematic study of the $Mn_xTaS_2$ series [37], in which high-resolution transmission electron microscopy (TEM) measurements directly established a $2H$ host structure for $Mn_{0.282}TaS_2$. The structural schematic in the inset of Fig. 1(a) illustrates dilute Mn intercalation into the van der Waals gaps of the $2H$-$TaS_2$ framework. Accordingly, we denote the sample as $2H$-$Mn_{0.089}TaS_2$ throughout this work.

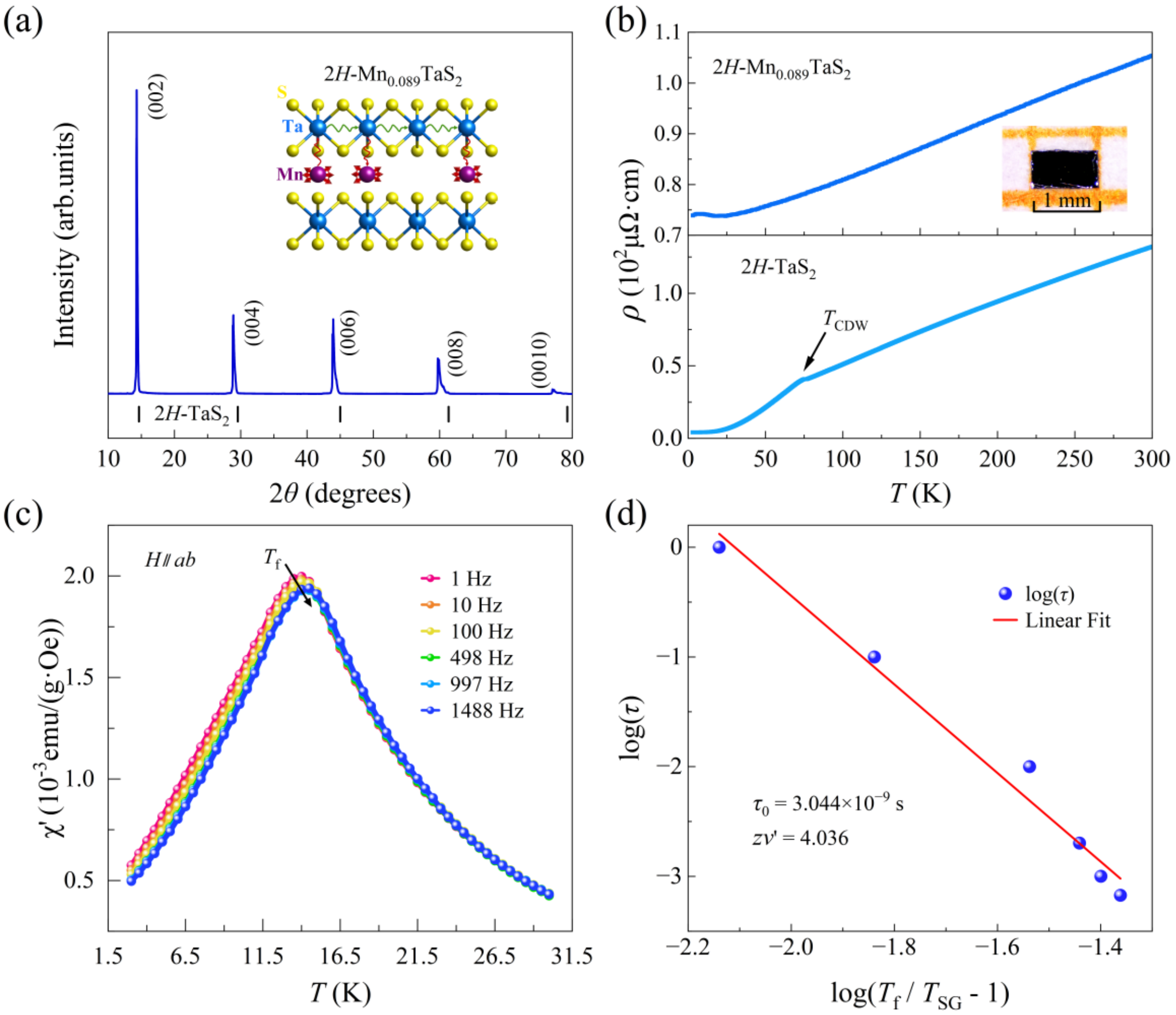

Fig. 1. Ambient-pressure characterization of $2H$-$Mn_{0.089}TaS_2$ single crystals. (a) Single-crystal XRD pattern of $2H$-$Mn_{0.089}TaS_2$. The vertical markers indicate the positions of the $(00l)$ reflections of pristine $2H$-$TaS_2$ for comparison. The inset schematically illustrates dilute Mn atoms intercalated into the van der Waals gaps of the $2H$-$TaS_2$ framework. (b) Temperature-dependent resistivity of $2H$-$Mn_{0.089}TaS_2$ and $2H$-$TaS_2$. (c) Frequency dependence of the real part of the *ac* susceptibility $\chi'$ measured with $H // ab$ under an excitation field of $H_{ac} = 3$ Oe. The freezing temperature $T_f$ shifts with frequency $f$. (d) Critical slowing-down analysis plotted as $\log(\tau)$ versus $\log(T_f/T_{SG}-1)$. The red solid line represents a linear fit.

The temperature-dependent resistivity exhibits an overall metallic behavior [Fig. 1(b)]. The characteristic resistivity anomaly associated with the CDW transition of pristine $2H$-$TaS_2$ is absent, suggesting that dilute Mn intercalation suppresses or strongly smears the CDW order. A shallow nonmonotonic feature is also observed at low temperature. As shown in Fig. S2 [41], an applied magnetic field substantially reduces the low-temperature resistivity and suppresses this feature. Together with the cluster spin-glass ground state identified below, this field dependence suggests a contribution from magnetic scattering associated with the Mn local moments. The detailed microscopic scattering mechanism, however, remains to be clarified. To determine the magnetic ground state, we measured the *ac* susceptibility under an excitation field of $H_{\mathrm{ac}} = 3$ Oe with $H$ // $ab$. The real part of the *ac* susceptibility exhibits a frequency ($f$)-dependent peak at the freezing temperature $T_{\mathrm{f}}$ [Fig. 1(c)], characteristic of glassy spin freezing. The data were analyzed using the critical slowing-down relation $\tau = \tau_0 (T_{\mathrm{f}}/T_{\mathrm{SG}}-1)^{-z\nu'}$ [42-44], where $\tau = 1/f$ is the relaxation time, $T_{\mathrm{SG}} = 13.8$ K is obtained by extrapolating $T_{\mathrm{f}}$ to $f = 0$, $\tau_0$ is the microscopic relaxation time, and $z\nu'$ is the dynamic critical exponent. A linear fit of $\log(\tau)$ versus $\log(T_{\mathrm{f}}/T_{\mathrm{SG}}-1)$ yields $\tau_0 = 3.044 \times 10^{-9}$ s and $z\nu' = 4.036$ [Fig. 1(d)]. Both values fall within the typical range for cluster spin glass systems [44], supporting a cluster spin glass ground state in $2H$-$Mn_{0.089}TaS_2$. A more detailed analysis of its magnetic behavior is provided in our recent work [37].

Next, we examined how the electronic transport of $2H$-$Mn_{0.089}TaS_2$ evolves under pressure. The temperature-dependent resistance remains metallic over the measured temperature range [Figs. 2(a) and (b)]. No superconducting transition is detected in the low- and intermediate-pressure region, in sharp contrast to pristine $2H$-$TaS_2$ [9], whose native superconductivity appears at low temperature. A distinct superconducting-like resistance drop appears when the pressure is increased into the megabar regime. Around 106.4 GPa, the low-temperature resistance shows a weak downturn, and this feature becomes progressively stronger with increasing pressure, as illustrated in the inset of Fig. 2(b). Because the base temperature of the PPMS measurements is limited, the transition cannot be followed to zero resistance in this pressure range. Measurements performed in a $^3He$ system at 147.2 GPa, however, reveal a zero-resistance state [Fig. 2(c)], confirming that the resistance drop corresponds to superconductivity. The superconducting transition is further supported by magnetic-field measurements, where the transition is systematically suppressed by applied fields. The extracted upper critical fields, summarized in the inset of Fig. 2(c), are well described by the Ginzburg-Landau (G-L) formula, $\mu_0 H_{\mathrm{c2}}(\mathrm{T}) = \mu_0 H_{\mathrm{c2}}(0)[1-(T/T_{\mathrm{c}})^2]/[1+(T/T_{\mathrm{c}})^2]$, yielding $\mu_0 H_{\mathrm{c2}}(0) \approx 2.7$ T. The corresponding superconducting coherence length is on the order of 11 nm, obtained from $\xi(0) = [\Phi_0/2\pi\mu_0 H_{\mathrm{c2}}(0)]^{1/2}$. Figure 2(d) shows the high-pressure Hall resistance $R_{yx}(H)$, exhibiting a linear field dependence. The effective Hall slope $\alpha$ $(=R_{yx}/H)$ is negative at 5.3 and 9.9 GPa, consistent with the ambient-pressure behavior [37], indicating dominant electron-type carriers. Noticeably, $\alpha$ changes sign and becomes positive at 14.2 GPa, indicating that the dominant Hall response changes from electron-like to hole-like between 9.9 and 14.2 GPa. With further compression, $\alpha$ remains positive but gradually decreases in magnitude.

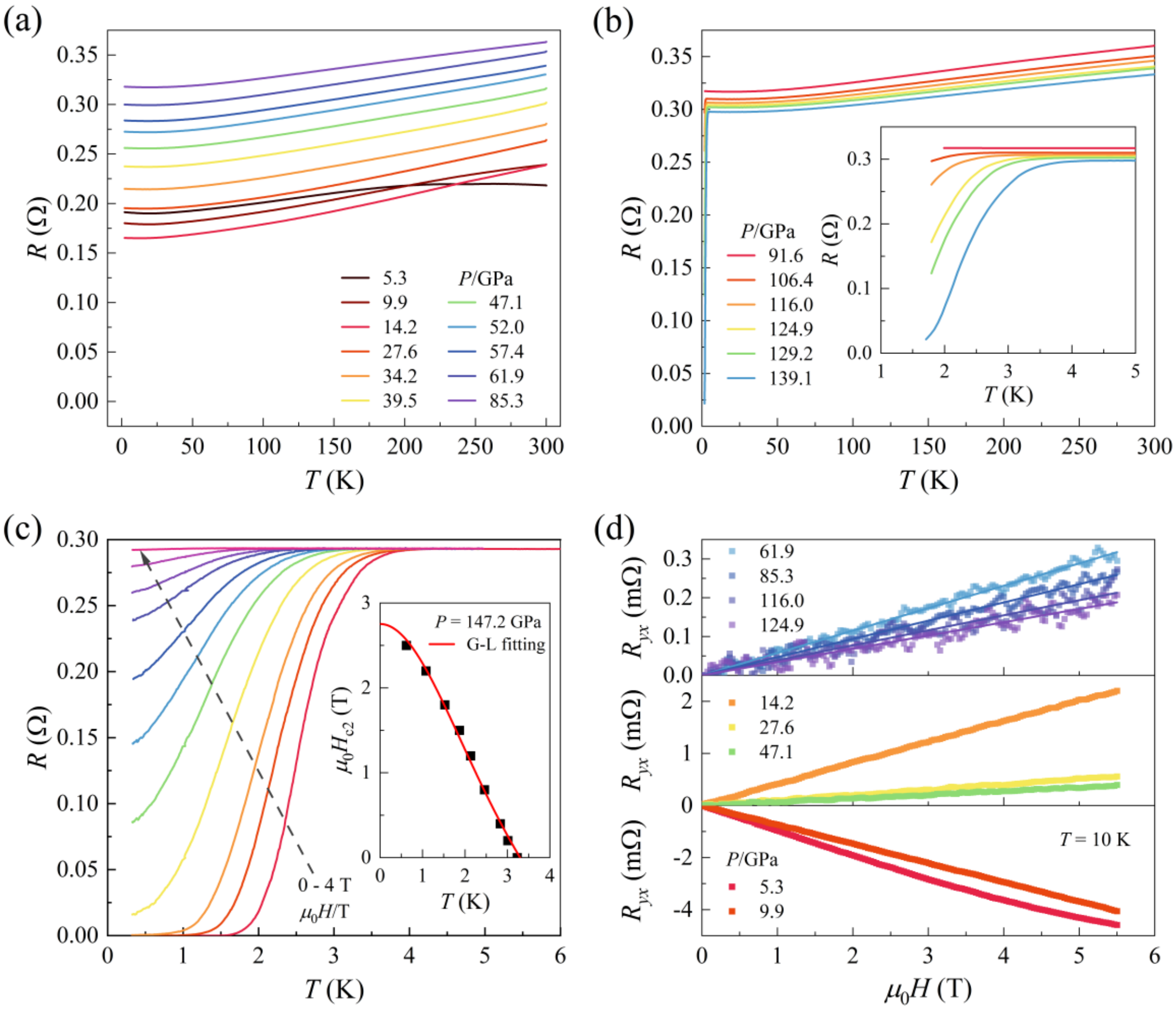

Fig.2. High-pressure electrical transport of $2H$-$Mn_{0.089}TaS_2$ single crystals. (a) and (b) Temperature-dependent resistance under various pressures. The inset of (b) shows an enlarged view of the low-temperature region. (c) Low-temperature resistance at 147.2 GPa measured in a $^3He$ system under magnetic fields from 0 to 4 T. The inset shows $\mu_0H_{c2}$(T) determined using the 90% normal-state resistance criterion. (d) Hall resistance $R_{yx}$ as a function of magnetic field under selected pressures at $T$=10 K.

To examine whether superconductivity is accompanied by a pressure-induced structural transition, we performed high-pressure XRD measurements up to 132.7 GPa, as shown in Fig. 3 (a). All diffraction peaks shift continuously toward higher angles with increasing pressure, as expected from lattice compression. No new diffraction peaks are resolved throughout the investigated pressure region. Thus, within the resolution of the present measurements, no structural phase transition is detected up to 132.7 GPa, although subtle structural distortions, stacking rearrangements, pressure-induced strain, or local disorder cannot be excluded. This behavior differs from that reported for pristine $2H$-$TaS_2$, where the high-pressure superconducting SC-II phase is accompanied by the appearance of additional Bragg reflections and a structural modification [9]. It should be noted, however, that the present laboratory-source XRD measurements are less sensitive to weak additional reflections than the synchrotron XRD measurements used to identify the high-pressure structural modification in pristine $2H$-$TaS_2$ [9]. Furthermore, the high-pressure XRD measurements extend only to 132.7 GPa and therefore do not directly probe the highest-$T_c$ point at 147.2 GPa.

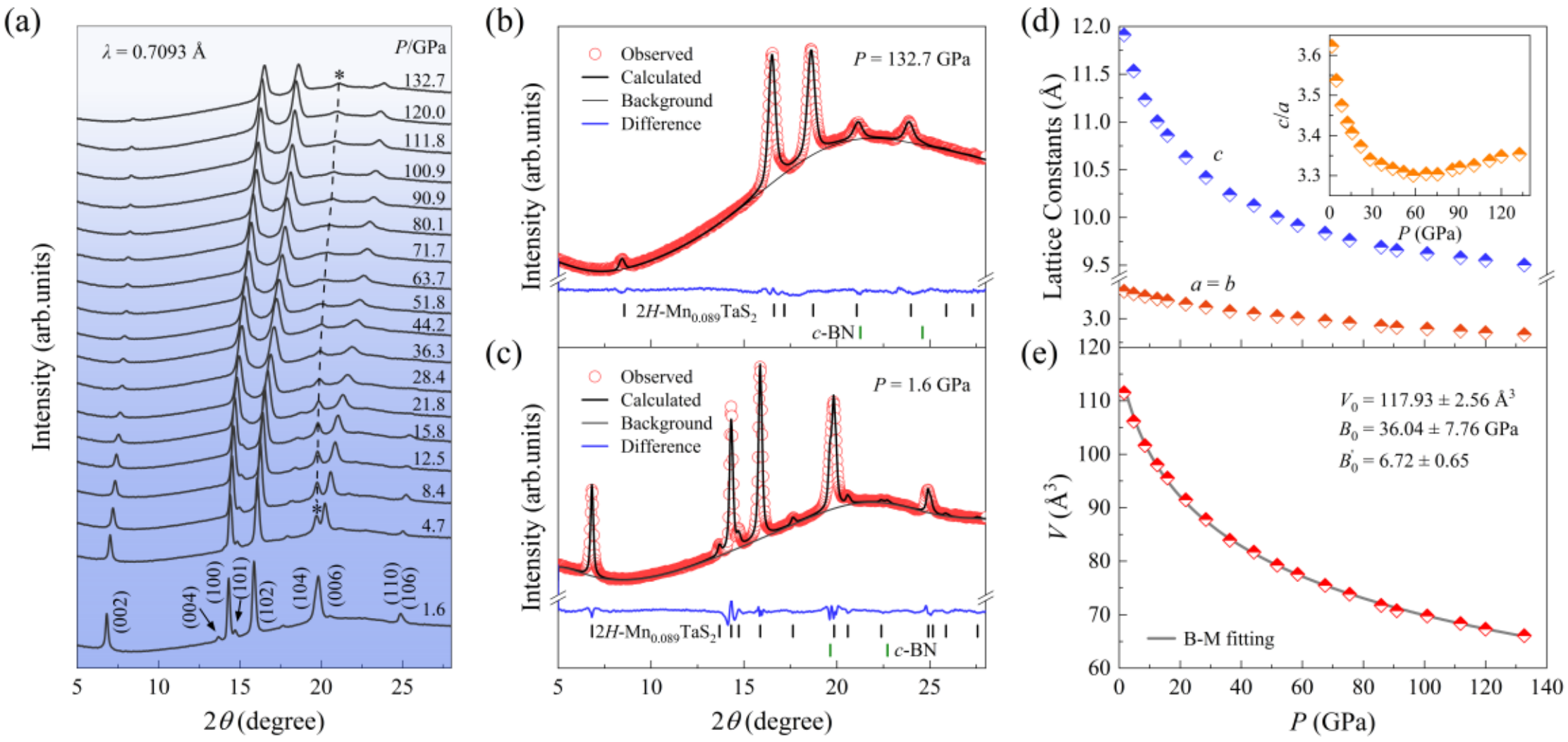

Fig.3. High-pressure XRD measurements of $2H$-$Mn_{0.089}TaS_2$. (a) XRD patterns collected up to 132.7 GPa. The peaks marked by asterisks originate from *c*-BN in the DAC environment. (b) and (c) Representative Rietveld refinements at 1.6 and 132.7 GPa, respectively. (d) Pressure dependence of the refined lattice parameters *a*, *b*, and *c*. The inset shows the axial ratio *c*/*a* as a function of pressure. (e) Pressure dependence of the unit-cell volume. The solid line is a fit to the third-order B-M equation of state.

The diffraction profiles over the investigated pressure range can be consistently described using the $P6_3/mmc$ structural model. Two representative refinements at 1.6 and 132.7 GPa are shown in Figs. 3(b) and (c), respectively. The refined lattice parameters and unit-cell volume are summarized in Figs. 3(d) and (e). The inset of Fig. 3(d) shows the pressure dependence of the axial ratio *c*/*a*. Upon initial compression, *c*/*a* decreases, indicating that the *c*-axis contracts more strongly than the in-plane lattice parameter. This behavior reflects the higher compressibility of the van der Waals gap at low pressures. With further compression, *c*/*a* becomes nearly pressure independent and then begins to increase above approximately 75 GPa. This behavior indicates a change in the relative interlayer and intralayer compressibility. Such an anomaly may be related to changes in the electronic structure, with an electronic topological transition representing one possible scenario [31, 45-47]. The unit-cell volume decreases smoothly with pressure and is well described by a third-order Birch-Murnaghan equation of state [Fig. 3(e)] [48], $P(V) = \frac{3}{2}B_0\left[\left(\frac{V_0}{V}\right)^{7/3} - \left(\frac{V_0}{V}\right)^{5/3}\right] \times \left\{1 + \frac{3}{4}(B_0' - 4)\left[\left(\frac{V_0}{V}\right)^{2/3} - 1\right]\right\}$, where $V_0$ is the unit cell volume at zero pressure, $B_0$ is the bulk modulus, and $B_0'$ is the first-order derivative of the bulk modulus. The fit yields $V_0 = 117.93 \pm 2.56$ $Å^3$, $B_0 = 36.04 \pm 7.76$ GPa, and $B_0' = 6.72 \pm 0.65$. The pressure dependence of $d_{002}$ (= $c/2$, corresponding to the interlayer spacing) for pristine 2*H*-$TaS_2$ is also included for comparison in Fig. S3 [9, 41]. Within the common pressure range below the structural modification of pristine 2*H*-$TaS_2$ near 80 GPa, the $d_{002}$ value of 2*H*-$Mn_{0.089}TaS_2$ remains systematically larger than that of the parent compound. Although $d_{002}$ decreases continuously in both systems upon compression, no clear convergence is observed, indicating that the Mn-intercalation-induced expansion along the interlayer direction persists throughout the comparable pressure range.

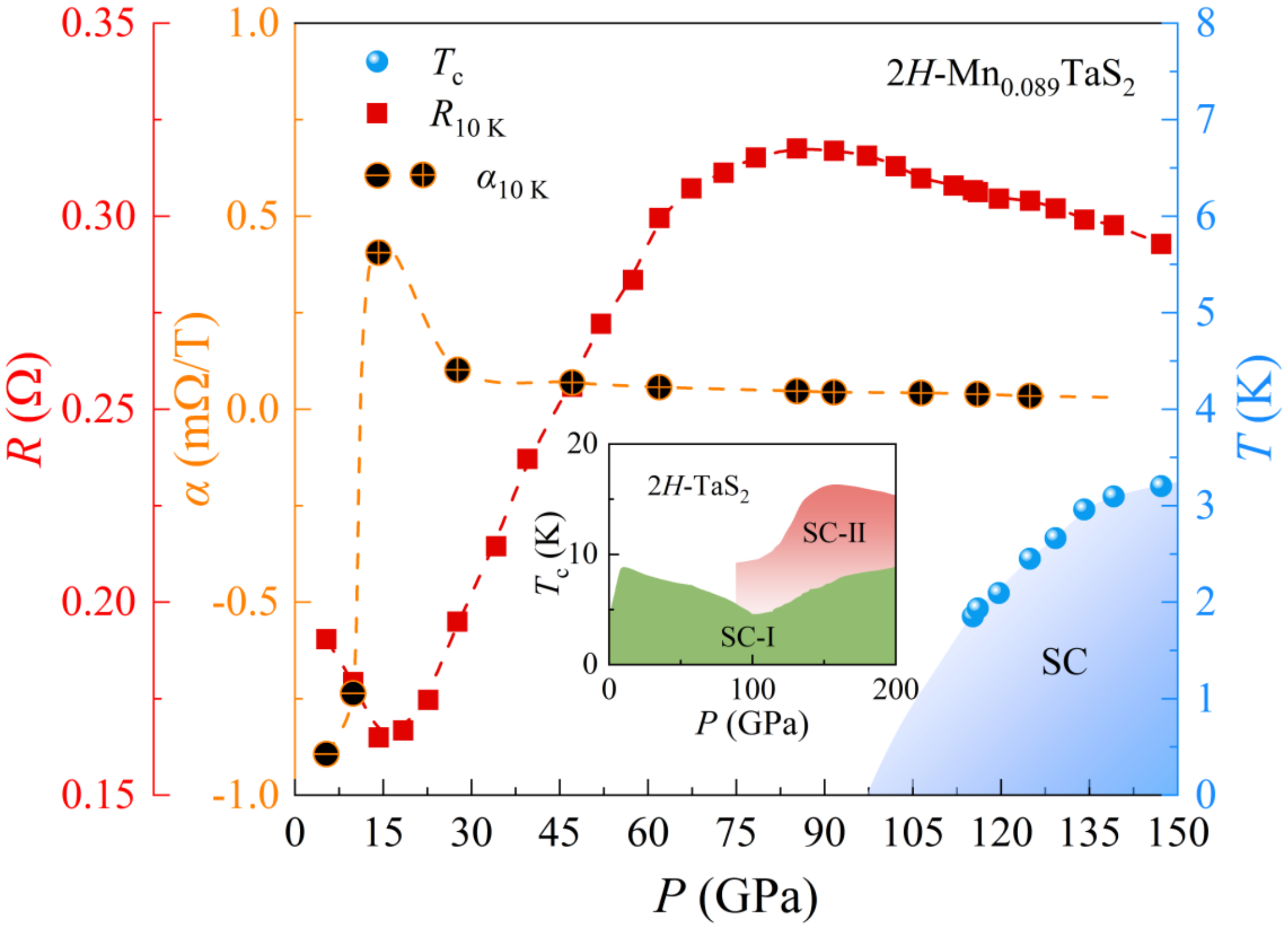

Fig.4. Temperature-pressure phase diagram of 2*H*-$Mn_{0.089}TaS_2$. The pressure evolution of the resistance at $T$ = 10 K ($R_{10K}$), Hall slope $\alpha$ at $T$ = 10 K ($\alpha_{10\ K}$), and superconducting transition temperature ($T_c$) is summarized. $T_c$ was determined using the 90% criterion of the normal-state resistance. The “+” and “-” symbols in $\alpha_{10\ K}$ denote dominant hole- and electron-type carriers, respectively. The blue-filled region marks the high-pressure superconducting phase, and the portion with $T_c$ < 1.8 K is extrapolated from the pressure evolution of $T_c$ at higher transition temperatures.

The inset shows a schematic temperature-pressure phase diagram of pristine $2H$-$TaS_2$, constructed based on the results reported in Ref. [9].

The pressure evolution of the transport quantities is summarized in the temperature-pressure phase diagram, as shown in Fig. 4. The low-temperature resistance $R_{10\ \mathrm{K}}$ first decreases upon compression and reaches a minimum in the vicinity of the Hall sign reversal between 9.9 and 14.2 GPa. The coincidence between the Hall sign reversal and the resistance minimum suggests a pressure-driven electronic reconstruction. Upon further compression, $R_{10\mathrm{K}}$ increases steadily and forms a broad maximum between approximately 80 and 90 GPa, before decreasing again above 90 GPa. Superconducting signatures appear after this high-pressure downturn of $R_{10\mathrm{K}}$. The superconducting transition temperature $T_c$ increases monotonically with pressure and reaches approximately 3.25 K at 147.2 GPa. Notably, the decrease in resistance above 90 GPa and the subsequent emergence of superconductivity occur at pressures higher than that at which the axial ratio $c/a$ begins to increase [Inset of Fig. 3(d)]. This correlation raises the possibility that a pressure-induced electronic reconstruction, potentially associated with the evolution of $c/a$, may be relevant to the high-pressure transport behavior and superconductivity. The phase diagram therefore divides the pressure response of $2H$-$Mn_{0.089}TaS_2$ into three regimes: a low-pressure metallic regime with electron-dominated Hall response, an intermediate-pressure hole-dominated regime with enhanced resistance, and a megabar regime in which superconductivity emerges.

The superconductivity in $2H$-$Mn_{0.089}TaS_2$ differs markedly from that in pristine $2H$-$TaS_2$ [8, 9, 11]. For comparison, a schematic temperature-pressure phase diagram of pristine $2H$-$TaS_2$ is included in the inset of Fig. 4. In the parent compound, the native low- and intermediate-pressure superconducting state, denoted as SC-I, persists over a broad pressure range. At higher pressures, a second high-pressure superconducting state, SC-II, develops near 86 GPa and reaches a much higher $T_c$. The emergence of SC-II is accompanied by structural transition and an increase in the hole-carrier density [9]. By contrast, the native low- and intermediate-pressure superconductivity in $2H$-$TaS_2$ is absent in the dilute Mn-intercalated crystal, and superconductivity appears only under extreme compression with a much lower $T_c$. This contrast shows that dilute Mn intercalation does not simply shift the pressure scale of pristine $2H$-$TaS_2$. Instead, it reconstructs the superconducting phase diagram. The absence of low- and intermediate-pressure superconductivity in $2H$-$Mn_{0.089}TaS_2$ is consistent with the pair-breaking effect of magnetic moments. Mn intercalation introduces robust local Mn moments together with random-site disorder and additional scattering channels. The observed cluster spin-glass ground state demonstrates that substantial magnetic disorder persists even at this dilute Mn concentration. Although the magnetic and nonmagnetic disorder contributions cannot be quantitatively separated from the present transport data, magnetic pair breaking is expected to play an important role in suppressing the native SC-I state, with disorder scattering providing an additional contribution. The high-pressure data further show that this suppression is not absolute, as superconductivity re-emerges under further compression. Despite these differences in their superconducting phase diagrams, $2H$-$Mn_{0.089}TaS_2$ shares several broad features with pristine $2H$-$TaS_2$, including a pressure-induced evolution toward hole-dominated transport and a nonmonotonic resistance response at high pressures [9]. These similarities suggest that pressure-driven electronic reconstruction plays an important role in the pressure response of both systems.

Several limitations should be acknowledged. First, the magnetic state of $2H$-$Mn_{0.089}TaS_2$ under megabar pressures has not been directly measured. The possibility that pressure modifies the effectiveness of magnetic pair breaking, enhances electronic itinerancy, or alters the magnetic interactions is therefore plausible but remains unverified. Given the local magnetic moments associated with Mn ions, magnetic fluctuations or other correlation effects may also contribute to the high-pressure superconducting state. However, the present data provide no direct evidence for unconventional pairing, and distinguishing a conventional electron-phonon mechanism from possible unconventional pairing scenarios will require further experimental and theoretical investigations. Second, although the single-crystal and powder XRD measurements support the predominant $2H$ structure and reveal no obvious macroscopic secondary crystallographic phase, microscopic inhomogeneity cannot be completely excluded. The spatially disordered distribution of dilute Mn ions may give rise to local variations in Mn concentration, stacking faults, or other structural variations below the sensitivity of the present measurements. Furthermore, although the zero-resistance state and its systematic suppression by an applied magnetic field provide compelling transport evidence for superconductivity, resistivity measurements alone cannot establish the superconducting volume fraction. Consequently, contributions from spatially inhomogeneous or minority regions to the superconducting conduction path cannot be ruled out. Direct magnetic measurements under megabar pressures will be important for establishing the superconducting volume fraction and clarifying the relationship between magnetism and superconductivity in this system.

# IV. CONCLUSION

In conclusion, we have investigated the high-pressure electronic and structural evolution of $2H$-$Mn_{0.089}TaS_2$. Under compression, the system remains metallic, undergoes a pressure-driven Hall sign reversal between 9.9 and 14.2 GPa, and develops superconductivity in the megabar regime, with $T_c$ increasing monotonically. High-pressure XRD measurements reveal no resolvable structural transition up to 132.7 GPa. Compared with pristine $2H$-$TaS_2$, dilute magnetic Mn intercalation suppresses the native superconductivity and gives rise to a distinct high-pressure superconducting regime. These findings highlight dilute magnetic intercalation as a route to tuning superconductivity in layered transition-metal dichalcogenides.

## ACKNOWLEDGMENTS

This work was partly supported by the National Natural Science Foundation of China (Grant Nos.12574020, 12474017, 12274101, 12204487, 12274369, 12274412, U2032215, and 12174397), the National Key R&D Program of China (Grants Nos. 2021YFA1600201 and 2023YFA1607402), the Young Scientists of Taishan Scholarship (Grant No. tsqn202408168), the Natural Science Foundation of Shandong Province (Grant Nos. ZR2022QA040, ZR2023JQ001, and ZR2023QA057), the Zhejiang Provincial Natural Science Foundation of China (Grant No. LZ25A040003), the Systematic Fundamental Research Program Leveraging Major Scientific and Technological Infrastructure, Chinese Academy of Sciences, under Contract No. JZHKYPT-4372021-08, and the Open Research Fund of the Pulsed High Magnetic Field Facility (Grant No. WHMFC2024025), Huazhong University of Science and Technology.

---

[1] S. Manzeli, D. Ovchinnikov, D. Pasquier, O.V. Yazyev, and A. Kis, 2D transition metal dichalcogenides, Nat. Rev. Mater. **2**, 17033 (2017).

[2] M. Chhowalla, H.S. Shin, G. Eda, L.-J. Li, K.P. Loh, and H. Zhang, The chemistry of two-dimensional layered transition metal dichalcogenide nanosheets, Nat. Chem. **5**, 263-275 (2013).

[3] J.A. Wilson, F.J. Di Salvo, and S. Mahajan, Charge-density waves and superlattices in the metallic layered transition metal dichalcogenides, Adv. Phys. **24**, 117-201 (1975).

[4] S.C. de la Barrera, M.R. Sinko, D.P. Gopalan, N. Sivadas, K.L. Seyler, K. Watanabe, T. Taniguchi, A.W. Tsen, X. Xu, D. Xiao*, et al.*, Tuning Ising superconductivity with layer and spin–orbit coupling in two-dimensional transition-metal dichalcogenides, Nat. Commun. **9**, 1427 (2018).

[5] B. Sipos, A.F. Kusmartseva, A. Akrap, H. Berger, L. Forró, and E. Tutiš, From Mott state to superconductivity in 1T-$TaS_2$, Nat. Mater. **7**, 960-965 (2008).

[6] A. Ribak, R.M. Skiff, M. Mograbi, P.K. Rout, M.H. Fischer, J. Ruhman, K. Chashka, Y. Dagan, and A. Kanigel, Chiral superconductivity in the alternate stacking compound 4Hb-$TaS_2$, Sci. Adv. **6**, eaax9480 (2020).

[7] A. Achari, J. Bekaert, V. Sreepal, A. Orekhov, P. Kumaravadivel, M. Kim, N. Gauquelin, P. Balakrishna Pillai, J. Verbeeck, F.M. Peeters*, et al.*, Alternating Superconducting and Charge Density Wave Monolayers within Bulk 6R-$TaS_2$, Nano Lett. **22**, 6268-6275 (2022).

[8] X.-M. Zhao, K. Zhang, Z.-Y. Cao, Z.-W. Zhao, V.V. Struzhkin, A.F. Goncharov, H.-K. Wang,

A.G. Gavriliuk, H.-K. Mao, and X.-J. Chen, Pressure tuning of the charge density wave and superconductivity in $2H-TaS_2$, Phys. Rev. B **101**, 134506 (2020).

[9] Q. Dong, J. Pan, S. Li, Y. Fang, T. Lin, S. Liu, B. Liu, Q. Li, F. Huang, and B. Liu, Record-High Superconductivity in Transition Metal Dichalcogenides Emerged in Compressed $2H\text{-}TaS_2$, Adv. Mater. **34**, 2103168 (2022).

[10] Y. Kvashnin, D. VanGennep, M. Mito, S.A. Medvedev, R. Thiyagarajan, O. Karis, A.N. Vasiliev, O. Eriksson, and M. Abdel-Hafiez, Coexistence of Superconductivity and Charge Density Waves in Tantalum Disulfide: Experiment and Theory, Phys. Rev. Lett. **125**, 186401 (2020).

[11] D.C. Freitas, P. Rodière, M.R. Osorio, E. Navarro-Moratalla, N.M. Nemes, V.G. Tissen, L. Cario, E. Coronado, M. García-Hernández, S. Vieira*, et al.*, Strong enhancement of superconductivity at high pressures within the charge-density-wave states of $2H-TaS_2$ and $2H-TaSe_2$, Phys. Rev. B **93**, 184512 (2016).

[12] B. Wang, Y. Liu, X. Luo, K. Ishigaki, K. Matsubayashi, W. Lu, Y. Sun, J. Cheng, and Y. Uwatoko, Universal phase diagram of superconductivity and charge density wave versus high hydrostatic pressure in pure and Se-doped $1T-TaS_2$, Phys. Rev. B **97**, 220504(R) (2018).

[13] Q. Dong, Q. Li, S. Li, X. Shi, S. Niu, S. Liu, R. Liu, B. Liu, X. Luo, J. Si*, et al.*, Structural phase transition and superconductivity hierarchy in $1T\text{-}TaS_2$ under pressure up to 100 GPa, npj Quantum Mater. **6**, 20 (2021).

[14] R.H. Friend, R.F. Frindt, A.J. Grant, A.D. Yoffe, and D. Jerome, Electrical conductivity and charge density wave formation in 4Hb $TaS_2$ under pressure, J. Phys. C: Solid State Phys. **10**, 1013 (1977).

[15] S. Wang, Y. Han, S. Sun, S. Wang, C. An, C. Chen, L. Zhang, Y. Zhou, J. Zhou, and Z. Yang, Pressure Induced Nonmonotonic Evolution of Superconductivity in $6R-TaS_2$ with a Natural Bulk Van der Waals Heterostructure, Phys. Rev. Lett. **133**, 056001 (2024).

[16] L.S. Xie, S. Husremović, O. Gonzalez, I.M. Craig, and D.K. Bediako, Structure and Magnetism of Iron- and Chromium-Intercalated Niobium and Tantalum Disulfides, J. Am. Chem. Soc. **144**, 9525-9542 (2022).

[17] T. Hatanaka, T. Nomoto, and R. Arita, Magnetic interactions in intercalated transition metal dichalcogenides: A study based on *ab initio* model construction, Phys. Rev. B **107**, 184429 (2023).

[18] A. Rahman, M.U. Rehman, M. Yousaf, M. Kiani, H. Zhao, J. Wang, Y. Lu, K. Ruan, R. Dai, Z. Wang*, et al.*, RKKY-type in-plane ferromagnetism in layered $Mn_{1/4}NbS_2$ single crystals, Phys. Rev. B **105**, 214410 (2022).

[19] S. Wu, Z. Xu, S.C. Haley, S.F. Weber, A. Acharya, E. Maniv, Y. Qiu, A.A. Aczel, N.S. Settineri, J.B. Neaton*, et al.*, Highly Tunable Magnetic Phases in Transition-Metal Dichalcogenide $Fe_{1/3+\delta}NbS_2$,

Phys. Rev. X **12**, 021003 (2022).

[20] S. Husremović, C.K. Groschner, K. Inzani, I.M. Craig, K.C. Bustillo, P. Ercius, N.P. Kazmierczak, J. Syndikus, M. Van Winkle, S. Aloni*, et al.*, Hard Ferromagnetism Down to the Thinnest Limit of Iron-Intercalated Tantalum Disulfide, J. Am. Chem. Soc. **144**, 12167-12176 (2022).

[21] N.L. Nair, E. Maniv, C. John, S. Doyle, J. Orenstein, and J.G. Analytis, Electrical switching in a magnetically intercalated transition metal dichalcogenide, Nat. Mater. **19**, 153-157 (2019).

[22] E. Maniv, N.L. Nair, S.C. Haley, S. Doyle, C. John, S. Cabrini, A. Maniv, S.K. Ramakrishna, Y.-L. Tang, P. Ercius*, et al.*, Antiferromagnetic switching driven by the collective dynamics of a coexisting spin glass, Sci. Adv. **7**, eabd8452 (2021).

[23] R.B. Regmi, H. Bhandari, B. Thapa, Y. Hao, N. Sharma, J. McKenzie, X. Chen, A. Nayak, M. El Gazzah, B.G. Márkus*, et al.*, Altermagnetism in the layered intercalated transition metal dichalcogenide $CoNb_4Se_8$, Nat. Commun. **16**, 4399 (2025).

[24] A. Sah, T.Y. Lim, C. Conner, A. Chakraborty, G. Vignale, T.-R. Chang, P. Sukhachov, and G. Bian, Altermagnetism, kagome flat band, and Weyl fermion states in magnetically intercalated transition metal dichalcogenides, npj Quantum Mater. **11**, 63 (2026).

[25] A.P. Sakhya, M.I. Mondal, M. Sprague, R.B. Regmi, A.K. Kumay, H. Sheokand, I.I. Mazin, N.J. Ghimire, and M. Neupane, Electronic structure of a layered altermagnetic compound $CoNb_4Se_8$, arXiv:2503.16670 (2025).

[26] M. Sprague, M.I. Mondal, A.P. Sakhya, R.B. Regmi, S. Sadhukhan, A.K. Kumay, H. Sheokand, I.I. Mazin, N.J. Ghimire, and M. Neupane, Observation of Altermagnetic Spin-Splitting in an Intercalated Transition Metal Dichalcogenide, Nat. Commun. **17**, 9935 (2026).

[27] M.K. Ray, M. Fu, Y. Chen, T. Chen, T. Nomoto, S. Sakai, M. Kitatani, M. Hirayama, S. Imajo, T. Tomita*, et al.*, Zero-field Hall effect emerging from a non-Fermi liquid in a collinear antiferromagnet $V_{1/3}NbS_2$, Nat. Commun. **16**, 3532 (2025).

[28] S. Mangelsen, P. Zimmer, C. Näther, S. Mankovsky, S. Polesya, H. Ebert, and W. Bensch, Interplay of sample composition and anomalous Hall effect in $Co_xNbS_2$, Phys. Rev. B **103**, 184408 (2021).

[29] J. Song, X. Zhang, C. Zhang, M. Zhang, K. Zhang, Y. Guo, D. Qiu, J. Liang, Y. Liu, J. Huang*, et al.*, Pressure-Modulated Quantum Melting of Spin Order in the Kondo Lattice $Mn_{1/4}TaS_2$, J. Am. Chem. Soc **147**, 27922-27931 (2025).

[30] H. Zhao, A. Rahman, M.U. Rehman, Y. Wang, Z. Wang, D. Mai, Y. Zhang, R. Dai, Z. Wang, X. Wang*, et al.*, Pressure-induced Sixfold Enhancement and Suppression of Topological Hall Effect in Two-dimensional Chiral Magnet $FeTa_3S_6$, Adv. Funct. Mater. **36**, e76516 (2026).

[31] J. Miao, J. Feng, W. Zhong, J. Xu, N. Hirao, H. Kadobayashi, S. Jiang, F. Chen, B. Chen, and B. Yue, Antiferromagnetic Quantum Critical Point and Superconductivity in Self-Intercalated TMD $V_{1/4}VS_2$ under High Pressure, Phys. Rev. Lett. **136**, 146501 (2026).

[32] X.M. Zhao, Z.Y. Li, Q.J. Hu, Y.H. Huang, L.C. Chen, Q.H. Mao, D.W. Zheng, J.Y. Yu, K.N. Li, Z.S. Wu*, et al.*, Nontrivial electrical transport properties and phase transitions of $Co_{1/3}NbS_2$ at high pressures, Spectrochim. Acta, Part A **358**, 127868 (2026).

[33] Z. Jiang, Y. Wang, D. Jiang, C. Li, K. Liu, T. Wen, Y. Xiao, P. Chow, S. Li, and Y. Wang, Pressure-Driven Sequential Lattice Collapse and Magnetic Collapse in Transition-Metal-Intercalated Compounds $Fe_xNbS_2$, J. Phys. Chem. Lett. **12**, 6348-6353 (2021).

[34] A.A. Abrikosov, and L.P. Gork'ov, Contribution to the Theory of Superconducting Alloys with Paramagnetic Impurities, Sov. Phys. JETP **12**, 1243 (1961).

[35] D.J. Scalapino, E. Loh, and J.E. Hirsch, *d*-wave pairing near a spin-density-wave instability, Phys. Rev. B **34**, 8190-8192 (1986).

[36] P. Monthoux, A.V. Balatsky, and D. Pines, Toward a theory of high-temperature superconductivity in the antiferromagnetically correlated cuprate oxides, Phys. Rev. Lett. **67**, 3448-3451 (1991).

[37] X. Li, Y. Liu, R. Lan, S. Yue, W. Song, Y. Sun, X. Yang, N. Zhou, and X. Luo, Evolution of the Magnetic Ground States in Mn-Intercalated 2*H*-$TaS_2$ Crystals, J. Am. Chem. Soc. **148**, 13644-13653 (2026).

[38] C. Prescher, and V.B. Prakapenka, DIOPTAS: a program for reduction of two-dimensional X-ray diffraction data and data exploration, High Pressure Res. **35**, 223 (2015).

[39] B.H. Toby, and R.B. Von Dreele, GSAS-II: the genesis of a modern open-source all purpose crystallography software package, J. Appl. Cryst. **46**, 544 (2013).

[40] Y. Akahama, and H. Kawamura, Pressure calibration of diamond anvil Raman gauge to 310 GPa, J. Appl. Phys. **100**, 043516 (2006).

[41] See Supplemental Material at http://link.aps.org/supplemental/xxxxxx for additional structural characterization and electrical transport data.

[42] J.A. Mydosh, Spin Glasses: An Experimental Introduction, Taylor and Francis, London 1993.

[43] P.C. Hohenberg, and B.I. Halperin, Theory of dynamic critical phenomena, Rev. Mod. Phys. **49**, 435-479 (1977).

[44] A. Kumar, B. Schwarz, H. Ehrenberg, and R.S. Dhaka, Evidence of discrete energy states and cluster-glass behavior in $Sr_{2-x}La_xCoNbO_6$, Phys. Rev. B **102**, 184414 (2020).

[45] J. Feng, C. Li, W. Deng, B. Lin, W. Liu, R.A. Susilo, H. Dong, Z. Chen, N. Zhou, X. Yi*, et al.*, Superconductivity Induced by Lifshitz Transition in Pristine $SnS_2$ under High Pressure, J. Phys.

Chem. Lett. **13**, 9404-9410 (2022).

[46] A. Polian, M. Gauthier, S.M. Souza, D.M. Trichês, J. Cardoso de Lima, and T.A. Grandi, Two-dimensional pressure-induced electronic topological transition in $Bi_2Te_3$, Phys. Rev. B **83**, 113106 (2011).

[47] M. Qi, C. An, Y. Zhou, H. Wu, B. Zhang, C. Chen, Y. Yuan, S. Wang, Y. Zhou, X. Chen*, et al.*, Pressure-driven Lifshitz transition in type-II Dirac semimetal $NiTe_2$, Phys. Rev. B **101**, 115124 (2020).

[48] F. Birch, Finite Elastic Strain of Cubic Crystals, Phys. Rev. **71**, 809-824 (1947).